\documentclass{preprint}
\usepackage{graphicx}
\graphicspath{{./}{figures/}}
\usepackage{amsmath}
\usepackage{amssymb}
\usepackage{xcolor}
\usepackage{booktabs}
\usepackage{array}
\usepackage{lineno}

\begin{document}

\title{Inversion of Characterization Data for Mixtures and Disordered Materials}

\author{
    Yannah J.U. Melle,$^{1,2}$
    Xiangrui Li,$^{1}$
    Jiawei Guo,$^{1}$
    Kumar Sundaram,$^{1}$
    Jazmyn Lu,$^{1}$
    Everett Grethel,$^{1}$
    Joshua Huang,$^{1}$
    Daniel Schwalbe-Koda,$^{1,*}$
    \\
    \vspace{1em}
    \normalfont{
        \small
        $^{1}$
        Department of Materials Science and Engineering, University of California, Los Angeles, CA, USA\\
        $^{2}$
        Department of Chemistry and Biochemistry, University of California, Los Angeles, CA, USA \\
        $^{*}$
        E-mail: dskoda@ucla.edu
    }
}

\maketitle

\begin{abstract}
Recovering atomic-scale models from diffraction, scattering, or spectroscopy data is an ill-posed inverse problem that becomes increasingly degenerate as materials become more disordered.
At the same time, advances in self-driving laboratories and computational materials design require computational models capable of handling increasingly complex, real-world datasets with little to no human supervision.
Here, we review how computational methods have been developed to tackle this inversion in an increasingly automated fashion.
First, we frame the problem as the inference of a posterior over structures, in which the likelihood relates candidate structures to the measurement and the prior selects among structures indistinguishable by a particular measurement.
Then, we survey methods from classical crystallographic solution and refinement to generative models conditioned on characterization data, specifically across mixtures and disordered materials, where learned priors carry a growing share of the inversion.
Finally, we discuss the limitations of each method, the gap between simulated and experimental data, the theoretical limits imposed by degenerate observables, and the benchmarks needed to evaluate inversion methods.
Addressing these challenges may extend automation toward materials whose properties are governed by disorder and processing history rather than by a single idealized structure.
\end{abstract}

\vspace{0.2cm}

\tableofcontents

\section{Introduction}
\label{sec:intro}

\begin{figure}[htb!]
    \centering
    \includegraphics[width=\textwidth]{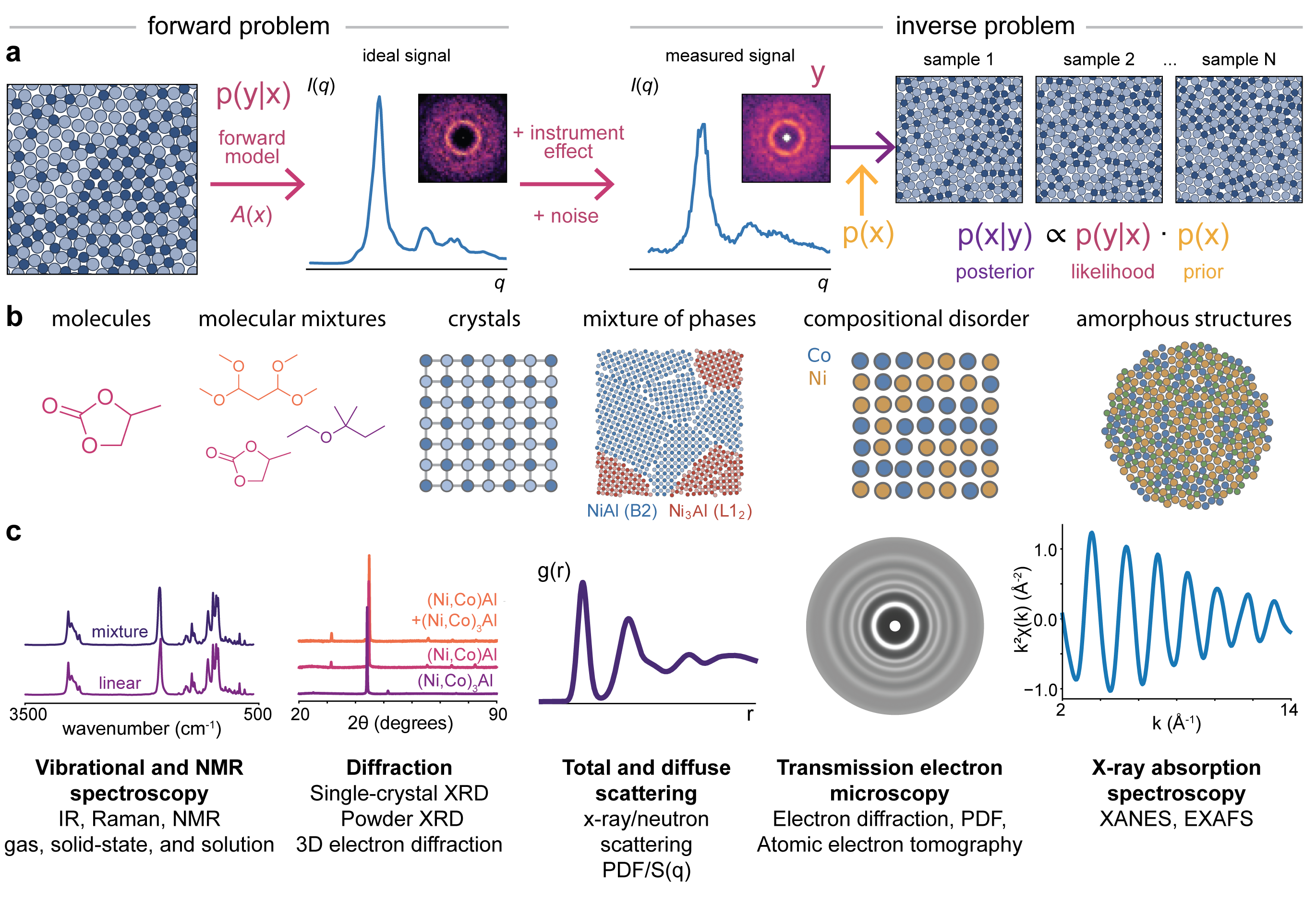}
    \caption{Inversion of characterization data across complex systems.
    \textbf{a.} In the forward problem (left), a forward model $A$ maps a  structure $x$ to an ideal signal $\hat{y}=A(x)$, shown here for the diffraction intensity $I(q)$ of an amorphous structure. Instrument effects and noise turn it into the measured signal $y$. Inversion (right) combines the likelihood with a prior to obtain the posterior, which is sampled as an ensemble of structures consistent with the measurement rather than a single solution.
    \textbf{b.} Six classes of systems that complicate the inversion of characterization data.
    \textbf{c.} Typical characterization techniques used to identify structures from \textbf{b}. Examples show IR spectra of a mixture and of the linear combination of its pure-component spectra, PXRD patterns of a phase mixture and of each phase, a PDF, an electron diffraction pattern, and an EXAFS spectrum.
    }
    \label{fig:fig1-cr}
\end{figure}

One of the core pillars of materials science is creating processing-structure-property relationships from experimental data.
Though structures span multiple scales, many of their properties can only be explained at the atomic or molecular level, and are thus challenging to observe directly.
Over the past century, characterization techniques such as electron microscopy, diffraction, scattering, and spectroscopy have been developed to probe atomic-scale variability in materials (Fig.~\ref{fig:fig1-cr}c).\cite{billinge2007problem,pennycook2006materials,rietveld1969profile,billinge2004beyond,rehr2005progress}
Traditionally, inferring atomic structure from these measurements relies on expert knowledge and well-established crystallographic workflows, which work best for ordered, single-phase samples.\cite{rietveld1969profile,harris2001contemporary,billinge2004beyond,keen2015crystallography}
However, a large share of materials driving important technologies falls outside this regime.
Structural materials, catalysts, battery electrodes and electrolytes, glasses, high-entropy alloys, nanoparticles, and liquid and organic structures are examples of systems that are not necessarily ordered or single-phase.
Thus, in many of these systems, the step from measured signal to structural model remains the limiting step in linking structure to properties in complex materials.

The inversion problem is known to be challenging even in ordered systems (Fig.~\ref{fig:fig1-cr}).\cite{giacovazzo2011fundamentals,hosemann1954homometric,leeman2024challenges,david2008structure,gagin2015accounting,vecsei2019,woo2026pxrdbench}
Disorder, however, leads to even higher uncertainty in the structure determination process, often making traditional inversion methods less reliable.
In non-ordered systems, the measured signal is a sum or average over many molecules, phases, or local environments, necessarily leading to information loss.
Furthermore, the complexity of the problem grows from determining a single structure to resolving an ensemble of structures.
Mixtures of molecules, mixtures of crystalline phases, compositional (substitutional) disorder, and amorphous structures are common cases that complicate determination from characterization data (Fig.~\ref{fig:fig1-cr}b).
In these examples, the amount of information available per degree of freedom decreases with increasing disorder in the systems.

To generalize the discussion of determining atomic-scale models from characterization data, we adopt the language of probabilistic inference.
Formally, given a measurement $y$ and a forward operator $A$ that maps each structure $x$ to a single characterization signal, inversion seeks a guess structure $\hat{x}$ for which $A(\hat{x})\approx y$, as depicted in Fig.~\ref{fig:fig1-cr}a.
This problem is generally ill-posed, as $A$ is lossy and not injective, meaning that multiple structures may share the same solution, even if not all structures are necessarily physical.
According to the Bayes rule, measurements and prior knowledge can be related by treating a structure $x$ as uncertain and assigning a probability to every candidate structure $p(x)$, leading to the posterior $p(x \mid y) \propto p(y \mid x)\, p(x)$.
The likelihood $p(y \mid x)$ encodes how well a candidate structure explains the measurement by comparing the prediction $\hat{y} = A(x)$ with the actual $y$, thus including assumptions on the noise and instrument effect.
On the other hand, the prior $p(x)$ estimates how likely a structure is considering physical constraints.

This short review is organized around this probabilistic perspective, analyzing each of the components related to the inversion of characterization data and exemplifying them with materials science applications (Fig.~\ref{fig:fig2-cr}a).
Section~\ref{sec:characterization} briefly discusses information losses related to the measurement $y$, the cost of forward models, and how the diversity of materials leaves inversion underdetermined, all of which limit the likelihood.
Section~\ref{sec:traditional} covers traditional inversion methods with hand-crafted priors, briefly discussing molecular structure elucidation, crystallographic refinement, and local structure refinement methods.
Building on recent advances in generative modeling, Section~\ref{sec:generative} reviews generative inversion with learned priors (Fig.~\ref{fig:fig3-cr}) considering different types of disorder.
Finally, Section~\ref{sec:perspectives} compares molecules and materials and discusses open-ended questions in the field, from theoretical limits, model and data limitations to benchmarking needs and implications beyond atomistic modeling.

\section{Forward models and the limits of the likelihood}
\label{sec:characterization}

\subsection{Sources of loss and constraints in characterization data}
\label{sec:information-loss}

When obtaining measurements $y$ from structures $x$, $y \approx A(x)$, the forward operator $A$ is not injective, posing a challenge for the inversion problem.
There are three key sources of information loss in $A$.
First, measurements can be insensitive to some features, symmetries, or transformations.
For instance, two-body pair distribution functions (PDFs) are invariant to rigid translations, rotations, and reflections, so they cannot resolve chiral features in structures\cite{duxbury2016unassigned} or degeneracies in distance lists.\cite{juhas2006ab,juhas2010crystal}
Second, characterization responses are often averages over many atomic configurations or structures.
For example, powder x-ray diffraction (PXRD) averages over crystallite orientations,\cite{david2008structure} element-selective spectroscopy modalities average over all sites of the probed element,\cite{frenkel2012applications,reif2021solid} and 4D-STEM and associated electron PDF average over small volumes to resolve local to mesoscale features.\cite{ophus2019four,gorelik2019towards}
Finally, limits in resolution (e.g., truncation of a structure factor\cite{farrow2011nyquist}) or line broadening (e.g., from anisotropic interactions,\cite{ashbrook2014new} thermal motion,\cite{thomas2013computing} or intermolecular interactions\cite{thomas2013computing,smiechowski2021}) introduce  information losses in the characterization pipeline.
Information losses can sometimes be mitigated by combining techniques that constrain some of the degeneracies in the data.
X-ray and neutron scattering weigh the partial pair correlations of multi-element materials differently,\cite{fischer2006neutron} extended x-ray absorption fine structure (EXAFS) adds element-specific distances, and nuclear magnetic resonance (NMR) crystallography enriches structural guesses by providing independent constraints from measured chemical shifts.\cite{bryce2017nmr,pickard2001all}
Thus, combining characterization techniques often makes the problem less underconstrained and reduces the space of degeneracy, increasing the reliability of solutions at the cost of extra measurements.

\subsection{Cost limitations}
\label{sec:forward}

Inversion of characterization data often requires computing the likelihood with a forward model $A$ that predicts the ideal signal $\hat{y} = A(x)$ of a candidate structure (Fig.~\ref{fig:fig1-cr}a).
Forward models differ in cost by many orders of magnitude depending on the characterization technique and how signals are computed, which limits their use in inversion approaches.
Scattering forward models can be inexpensive and analytical, approximated directly from atomic positions and scattering factors, especially for x-ray or neutron scattering modalities.\cite{waasmaier1995new,sears1992neutron}
Spectroscopic observables such as EXAFS and x-ray absorption near-edge structure (XANES), in contrast, depend heavily on the electronic structure of the materials.
Thus, many are typically computed from first principles and may be orders of magnitude more expensive than analytical scattering models.
Examples include real-space multiple-scattering codes such as FEFF,\cite{rehr2000theoretical,rehr2010parameter} NMR shifts in solids with electronic structure methods,\cite{pickard2001all} and vibrational spectra with anharmonic corrections\cite{barone2005anharmonic} or from dipole and polarizability correlation functions sampled by molecular dynamics.\cite{thomas2013computing}
Machine-learned surrogates attempt to bypass the accuracy-speed trade-offs that often bottleneck interpretation of spectroscopic data.
Models trained on first-principles data for XANES,\cite{carbone2020machine} NMR shifts,\cite{paruzzo2018chemical} and infrared spectra\cite{gastegger2017machine} can predict these signals at a fraction of the cost of a full calculation.
Nevertheless, at best, they reproduce their reference method, and their accuracy degrades for structures dissimilar from their training data, which may bias the likelihood estimates.

\subsection{Diversity of materials is a source of underdetermination}
\label{sec:scales}

In addition to losses and limitations in forward models, inversion of characterization data is often underdetermined due to the search space itself.
When the independent observations are fewer than the structural degrees of freedom, the prior $p(x)$ plays a pivotal role in ranking the many structures that reproduce a given measurement.
The size of this space varies widely with the class of materials.
In molecules, the unknown is often a discrete molecular graph sampled from a vast chemical space, from $1.7\times10^{11}$ molecules containing up to 17 heavy atoms~\cite{ruddigkeit2012enumeration} to an estimated chemical space of $10^{60}$ drug-like molecules.\cite{bohacek1996art}
Because spectral data constrain only part of the graph, inversion yields a ranked set of near-degenerate candidates rather than a unique structure.\cite{elyashberg2011contemporary,burns2019role}
In crystals, periodicity reduces the unknowns to tens of parameters of a small asymmetric unit, which hundreds to thousands of reflections overdetermine once the phases are recovered.\cite{giacovazzo2011fundamentals}
The local structure, however, may remain undetermined because Bragg intensities are insensitive to local deviations from the average structure.\cite{keen2015crystallography,welberry2016one}
When periodicity is lost, models may contain $10^{3}$ to $10^{5}$ atoms and the target becomes an ensemble of configurations.\cite{deringer2021origins}
For instance, a PDF with $Q_{\max}=25$\,\AA$^{-1}$ fitted over 30\,\AA{} contains at most about 240 independent points,\cite{farrow2011nyquist} against $3\times10^{4}$ degrees of freedom for $10^{4}$ atoms, and these points must also separate $n(n+1)/2$ partial correlations for $n$ species.\cite{faber1965theory}

By extension, mixtures increase the complexity of the problem.
The number, identity, and fraction of components add to the unknowns of each mixture, while the measurement remains a single signal.
Components with similar signals make the deconvolution degenerate,\cite{keshava2002spectral,melle_automatic_2026} challenging the inversion of mixture data.
Thus, as mixtures contain more components and materials become more disordered, the information per structural degree of freedom decreases, and the prior carries a correspondingly larger share of the inversion.

\begin{figure}[htb!]
    \centering
    \includegraphics[width=\textwidth]{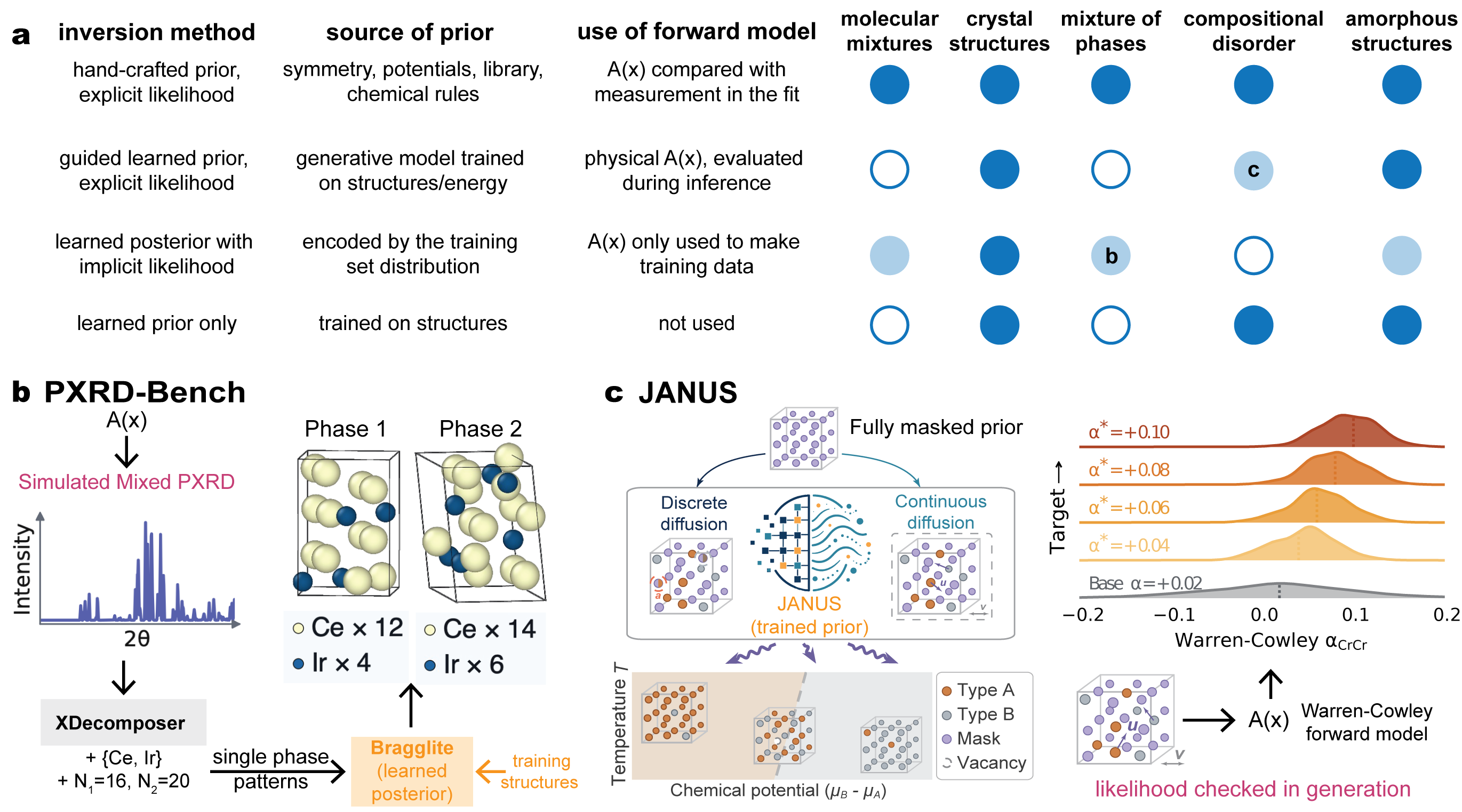}
    \caption{Summary of inversion strategies across complex systems.
    \textbf{a.} Strategies for inverting characterization data across materials.
    Dark, light, and empty circles represent areas that are well-explored, emerging, and opportunities, respectively.
    \textbf{b.} Example of a two-phase recovery workflow from PXRD-Bench.  XDecomposer\cite{gao2026xdecomposer} separates a simulated mixed pattern into single-phase patterns, and Bragglite generates each structure from its pattern, the elements in the mixture, and the number of atoms in the cell of each phase.
    Adapted from Woo \textit{et al.}\cite{woo2026pxrdbench} with permission.
    \textbf{c.} Example of JANUS, a diffusion model trained using energy rather than on structures from a database.
    The model is conditioned on temperature and chemical potential difference, and at inference is steered toward target Warren-Cowley short-range order parameters, shown for $\alpha_{\mathrm{CrCr}}$. Adapted from Blessing \textit{et al.}\cite{blessing2026janus} with permission.
    }
    \label{fig:fig2-cr}
\end{figure}

\section{Hand-crafted priors: traditional methods for inverting characterization data}
\label{sec:traditional}
\subsection{Molecular structure elucidation}
\label{sec:mol-traditional}

For molecules, inversion is often an identification task rather than full reconstruction of atom identities and positions, as the target can be specified as a discrete molecular graph.
The most direct approach to identification is to match a measured spectrum against reference libraries of known compounds, such as the infrared (IR) and mass spectrometry libraries and NMR databases,\cite{lu_deep_2024,nist_webbook,chu1999nist_ir_database,aist_sdbs,stein_mass_2012,kuhn_twenty_2024} ranking entries by a similarity score and applying a threshold to separate known from unknown spectra.\cite{cowger_open_2025,stein_mass_2012}
In this view, the library itself is the hand-crafted prior, as it assigns zero probability to every compound outside it.
When limited experimental spectrum-structure pairs are available, accuracy decreases and false positives increase for spectra outside the library.\cite{lu_deep_2024}
Libraries have been extended with spectra simulated with density functional theory (DFT) or molecular dynamics (MD), or predicted by empirical and machine learning (ML) models,\cite{lu_deep_2024,alberts2024_ir_transformer,zipoli_ir-nmr_2025,kuhn_twenty_2024,jonas_prediction_2022,mcgill_predicting_2021,alberts2025_31p_nmr} but the accuracy of these spectra can still limit identification.\cite{lu_deep_2024,jonas_prediction_2022,wenk2023}
Cross-modal retrieval models avoid computing spectra by embedding spectra and structures in a shared space, so a measured spectrum is searched directly against a library of structures.\cite{yang2021,kanakala_spectra_2024,rocabert-oriols_multi-modal_2025,lu_vib2mol_2026}
Nevertheless, these models still require the compound to be in the candidate library, and very few have been tested on mixtures, e.g., using simulated Raman spectra of reaction mixtures.\cite{lu_vib2mol_2026}

In the limit of manual interpretation, structures can be proposed via expert interpretation of group frequencies, chemical shifts, and coupling patterns.\cite{smith2009,wu_transformer-based_2025,alberts2025_ir_benchmarks}
Given its reliance on human labor, this process is costly and error-prone.
Furthermore, incorrectly assigned structures still persist in the literature\cite{howarth_dp5_2022} and limit the throughput of automated synthesis platforms that produce molecules faster than they can be characterized.\cite{fine2020,jung_automatic_2023}
Computer-assisted structure elucidation (CASE) automates data interpretation without requiring the compound to be in a library.
CASE enumerates the structures consistent with the molecular formula and selected constraints (e.g., 1D and 2D NMR), then ranks them by comparing predicted and measured spectra.\cite{wenk2023,elyashberg2023,jonas_prediction_2022}
As the number of candidates grows combinatorially with molecular size, pre-defined constraints from experts or database statistics are still needed to make the search tractable.\cite{mckay2022,aurich_advances_2026,wenk2023}
Ultimately, however, the ranking depends on the quality of the forward model predicting the spectrum.
Empirical predictors fail for atomic environments missing from their database, DFT is reasonably accurate but too costly beyond the few top-ranked candidates, and ML can generalize poorly to molecules outside of their training data.\cite{jonas_prediction_2022,wenk2023,elyashberg2023,howarth_dp5_2022,lu_deep_2024,rocabert-oriols_multi-modal_2025}

When chemical identification is extended to mixtures, the target becomes a set of components and their fractions, thus combinatorially scaling the problem above.
Gas chromatography coupled to mass spectrometry (GC-MS) facilitates this process by separating components before measurement, identifying each against electron-ionization libraries.\cite{stein_mass_2012}
When GC-MS is not used, mixtures are elucidated by modeling the spectrum as a weighted sum of pure-component spectra.\cite{dejuan2021}
Though algorithms such as constrained least squares against a library of simulated pure-component spectra identify components well in gas-phase mixtures, their accuracy drops in the liquid phase because broadened features make the spectra of different molecules nearly identical (Fig.~\ref{fig:fig4-cr}b).\cite{melle_automatic_2026}
As an alternative, multivariate curve resolution decomposes a set of mixture spectra with varying component amounts, such as spectra recorded during a reaction, into pure spectra and concentrations without a predefined library.
However, many deconvolutions fit the data equally well unless additional constraints are imposed, so the result is degenerate.\cite{dejuan2021,sawall2018}
Finally, data-driven classifiers instead predict whether each candidate compound is present in a Raman, $^{1}$H NMR, or IR mixture spectrum, and are trained on mixtures built from the same weighted sums.\cite{wangb2025,wei2022,dong2026, tan_deepmir_2025}

\subsection{Crystal structure solution and Rietveld refinement}
\label{sec:crystal}

For ordered crystals, the existence of a periodic lattice leads to discrete Bragg reflections and symmetry assumptions, all of which constrain the search space of structures.
The most common inversion in these systems is deriving structural data from x-ray diffraction (XRD) patterns, which is performed in two steps.
For single-crystal XRD data, Patterson methods and charge flipping strategies try to recover phase information directly from the measured intensities, using only weak and general priors such as the positivity and atomicity of the electron density, and return a structure.\cite{patterson1934fourier,oszlanyi2004ab,OszlanyiSuto2008}
For PXRD, overlaps in individual reflection intensities force structure solving to be performed in direct space, where candidates are generated and scored against the measured pattern by global optimization after indexing the unit cell.\cite{david2008structure,kaduk2021powder}
These searches rely on more specific priors, typically the known composition and the connectivity of molecular units.

After an initial guess is selected from the diffraction data, it is refined against individual reflection intensities for single crystals, or against the full diffraction pattern with Rietveld refinement for powders.\cite{rietveld1969profile,mccusker1999rietveld,kaduk2021powder}
By fitting the whole profile with weighted least squares rather than relying on individual peak intensities, Rietveld refinement handles overlapping reflections, atomic positions, occupancies, displacement parameters, lattice parameters, and background and peak-shape terms together.
The fit corresponds to maximum-likelihood estimation under noise, while the space group, composition, and restraints on bond lengths and angles act as a strong hand-crafted prior.

Rietveld refinement extends to phase mixtures and compositional disorder, but it needs explicit phases to optimize against, usually proposed with search-and-match against a database.
In mixtures, the weight fraction of each phase follows from its refined scale factor and the mass and volume of its unit cell,\cite{hill1987quantitative} though multiple confounding factors can lead to different fraction values.\cite{bish1988quantitative}
In disordered systems, fractional site occupancies are also optimized against x-ray and neutron data.
Despite its generality, the periodicity that makes crystalline inversion tractable can also limit it in more complex scenarios.
By optimizing against an average unit cell, Rietveld refinement can miss local deviations, such as correlated displacements and chemical short-range order, which produce diffuse scattering between and under the peaks.\cite{keen2015crystallography,egami2012underneath}
Furthermore, imperfect background, signals from unknown phases, or amorphous signals bias the refined parameters and lead to underestimated uncertainties.\cite{gagin2015accounting}
In the limit of a disordered material, refinement against PXRD becomes increasingly limited, as the characterization signal becomes less informative while local structures drastically increase in complexity.

\subsection{Elucidating local structures from total scattering and x-ray absorption}
\label{sec:rmc}

When long-range order cannot be fully assumed, structure determination often relies on describing local motifs from characterization data.
These models predefine a small number of parameters related to chemical bonds or local geometries, and later optimize them against total scattering or x-ray absorption data.
For crystalline and noncrystalline materials, small-box refinement fits a unit-cell or nanoparticle model to the one-dimensional PDF over a chosen range of interatomic distances, capturing the local distortions from the average structure.
In chemical short-range order, diffuse scattering can be analyzed in three dimensions and mapped into local correlations that differ from the average structure.
Finally, x-ray absorption spectroscopy (XAS) probes the local environment of a selected element through the near-edge region (XANES) and the extended fine structure (EXAFS), which reveals bond lengths and coordination numbers.
While this process can be performed with hand-crafted structures and classical optimizers, recent works train ML models to interpret XAS data, then determine cluster structures that match the interpretation.\cite{timoshenko2017}
Nevertheless, these approaches can only find distortions, ordering, or clusters modeled by the parameters.

Reverse Monte Carlo (RMC)\cite{mcgreevy1988reverse} is the analogue of Rietveld refinement for disordered materials and, in principle, can be made entirely non-parametric.
RMC evolves a large configuration by random moves that are accepted or rejected to minimize the misfit with the measured structure factor $S(Q)$ or PDF without assuming a specific structure.
Because the optimization process is agnostic to the data type, RMC can jointly fit scattering and spectroscopic modalities,\cite{mcgreevy2001reverse} along with many other extensions that constrain average structural assumptions.\cite{tucker2007rmcprofile}
Despite the advantage of the general optimization, total-scattering data typically underdetermine the three-dimensional structure. The posterior is non-zero for every configuration that fits the data, and the data alone cannot favor one configuration over another.
Since disordered configurations vastly outnumber ordered ones, RMC tends to return ``high-entropy'' solutions:\cite{cliffe2010structure} disordered configurations with unphysical bond angles, coordination, and variable medium-range order statistics (Fig.~\ref{fig:fig4-cr}c).
To counteract this effect, structural priors are imposed to limit the number of solutions for the data, e.g., targeting a particular coordination number or geometry during the RMC process.
Physical priors based on interatomic interactions are also used when enhancing RMC methods.
For instance, empirical potential structure refinement (EPSR) locally optimizes an empirical potential to drive local structures to reproduce a given measurement,\cite{soper1996empirical} hybrid RMC adds an empirical energy term to the optimization objective,\cite{opletal2002hybrid} and higher-order strategies may include forces to refine the models.\cite{pandey2015force}
These strategies tend to improve physical realism of proposed configurations, but strongly depend on hand-tuned constraints or a reliable potential.
Nevertheless, none removes the degeneracy of the observable itself, since the prior still selects among configurations that already fit the data.

\begin{figure}[htbp]
    \centering
    \includegraphics[width=\textwidth]{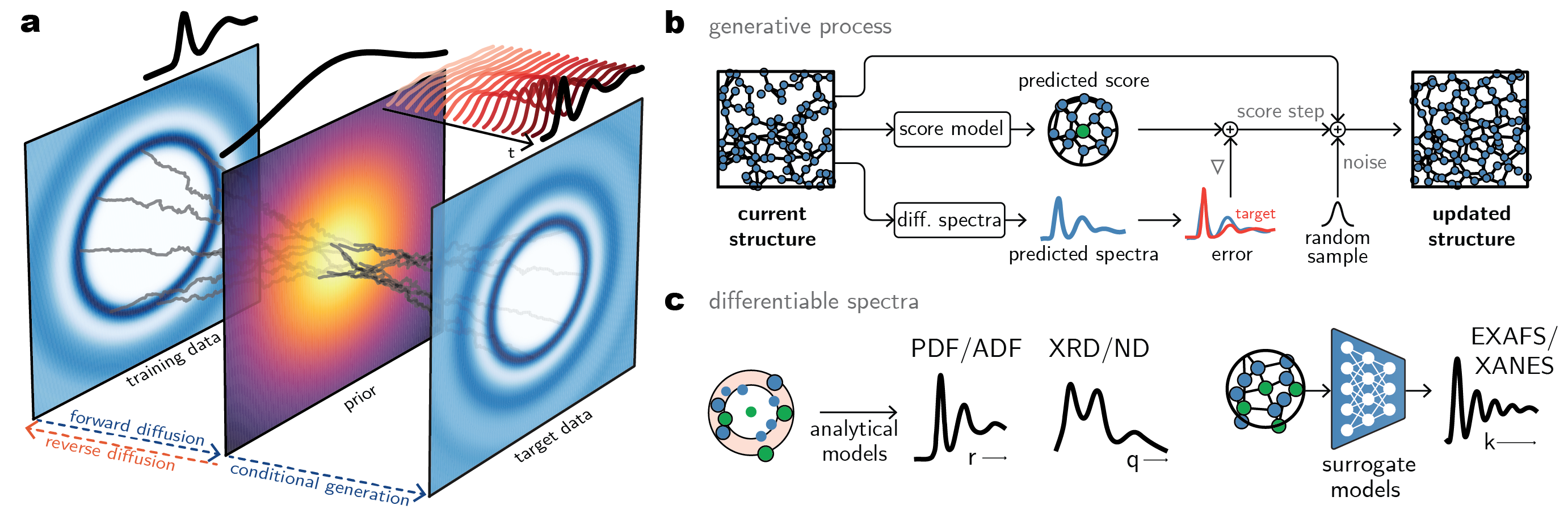}
    \caption{Generative inversion workflow illustrated by GLASS.
    \textbf{a.} Conceptual overview of the forward and reverse diffusion processes that map the prior to the training data, and of conditional generation from the prior toward the target data.
    \textbf{b.} Conditional reverse denoising process used to generate structures guided by spectroscopic data.
    \textbf{c.} Differentiable observables that enable gradient-based conditional sampling, using analytical models or surrogate models.
    }
    \label{fig:fig3-cr}
\end{figure}

\section{Learned priors: generative inversion of characterization data}
\label{sec:generative}

The limitations of hand-crafted priors discussed above motivate treating inversion as sampling from a learned distribution rather than as optimization of a single structure.
Traditional methods search a structural space for a configuration that best fits the data, with a prior that is either too weak to select physical structures, too specific to transfer between systems, or too challenging to exhaust beforehand with libraries.
Generative models instead learn a distribution over plausible structures from existing data, and thus supply a structural prior that captures chemical and physical constraints without hand-tuned rules.
This has been explored extensively for molecules and inorganic materials with variational autoencoders,\cite{gomez2018automatic,noh2019inverse} generative adversarial networks,\cite{kim2020generative,zhao2021high} autoregressive transformers and language models,\cite{antunes2024crystal,gruver2024fine} denoising diffusion and score-based models,\cite{zeni2025generative,jiao2023crystal} and flow matching,\cite{miller2024flowmm,luo2025crystalflow} using representations that range from molecular graphs and point clouds\cite{samanta2020nevae,hoogeboom2022equivariant} to periodic crystals.\cite{jiao2023crystal,zeni2025generative}
Once this prior is available, a measurement can be introduced as a condition to steer sampling (Fig.~\ref{fig:fig3-cr}a).
Within this approach, inversion of characterization data becomes a sampling problem, where structures that look reasonable under the prior and agree with the characterization data are drawn from a posterior rather than simply minimizing a loss function under hand-crafted constraints.
This reformulation has several practical consequences.
First, because each sample is a complete structure, repeatedly sampling from the learned distribution produces many candidates compatible with the same measurement, which can provide uncertainty bounds that are costly to obtain with point estimates.
Second, because the prior is learned once and a measurement is used only at sampling time, the same model can be applied to many measurements and, in principle, to different observables.
Finally, these models can describe large, disordered structures for which traditional priors fail, making them promising for realistic applications and for a stronger connection with experimental measurements.
Nevertheless, a learned prior only selects among structures when they are meaningfully close to the relevant space of structures and observables.
Therefore, the quality of the inversion depends on the coverage of the training distribution and on the accuracy of the forward models that relate structures to measurements (Section~\ref{sec:forward}).

\subsection{Molecular mixtures}
\label{sec:gen-molecules}

Generative inversion treats molecular structure elucidation as a conditional generation process: a model receives a measured spectrum and outputs the structure directly as a SMILES string or molecular graph, thus not being restricted to a library.\cite{alberts2024_ir_transformer,hu_deep_2025,wang_diffspectra_2025,yang_diffnmr_2025}
These models were first developed for pure compounds and are the starting point for mixture models.\cite{ficarra_language_2025,lu_vib2mol_2026}
Encoder-decoder transformers generate the SMILES string one token at a time from NMR, IR, or Raman spectra,\cite{yao_conditional_2023,hu_accurate_2024,alberts2024_ir_transformer,alberts2025_ir_benchmarks,wu_transformer-based_2025,wu_multimodal_2025,lu_vib2mol_2026} either by pretraining on molecular structures first\cite{yao_conditional_2023,hu_pushing_2025} or by contrastive learning that places the embedding of each spectrum close to that of its matching structure.\cite{lu_vib2mol_2026}
Nevertheless, generating one token at a time allows an early error to propagate to the rest of the structure.\cite{yang_diffnmr_2025,wang_diffspectra_2025}
Diffusion models avoid this by refining all atoms and bonds together over many denoising steps, guided by an encoding of the spectrum.\cite{wang_diffspectra_2025,yang_diffnmr_2025}
Continuous diffusion has been used to generate the molecular graph and the three-dimensional coordinates of each atom from IR, Raman, and UV-Vis spectra,\cite{wang_diffspectra_2025} while discrete diffusion, which randomly changes atom types and bonds, can generate molecular graphs from $^{1}$H and $^{13}$C NMR peak lists.\cite{yang_diffnmr_2025}
Because each denoising run can produce a different structure, Wang \textit{et al.} reported that single generation runs are correct for 40.76\% of simulated test spectra, whereas ten generations from the same spectrum contained the correct structure for 99.49\%.\cite{wang_diffspectra_2025}
Repeated sampling thus produces many structures consistent with the same measurement, which is how generative models sample the posterior.

Generative inversion of mixture spectra has only recently been explored.\cite{ficarra_language_2025,lu_vib2mol_2026}
One approach adapted an IR transformer developed for pure compounds to predict the structure of one component of a binary mixture, given its molecular formula and concentration.\cite{ficarra_language_2025,alberts2024_ir_transformer,alberts2025_ir_benchmarks}
During training, an auxiliary network learned to reconstruct the pure-component spectrum of the target from the encoded mixture spectrum, which acts as an unmixing step within the model and improved accuracy.\cite{ficarra_language_2025}
Nevertheless, accuracy was lower for measured condensed-phase mixtures than for mixtures built from gas-phase spectra.
Similarly, a model trained on IR and Raman spectra of pure compounds lost accuracy on simulated Raman spectra of reaction mixtures, and recovered it when retrained on mixture spectra.\cite{lu_vib2mol_2026}
Both studies inherit the linear-mixing assumption of traditional methods (Section~\ref{sec:mol-traditional}), and neither recovers all components of a mixture together with their fractions.
One recent example by some of us bypasses the problem of separating between structures by learning how to unmix IR spectra rather than necessarily identifying between molecules.\cite{gan2026slotir}
Nevertheless, a general-purpose, generative inversion method for real condensed-phase mixtures remains open.

\subsection{Mixtures and disorder in crystalline materials}
\label{sec:gen-crystals}

Mixtures of crystals are similar to their molecular counterparts in terms of complexity.
In crystals, long-range order is retained, but even mostly crystalline samples may contain several other phases, from impurities, non-crystalline structures, or disordered systems.
When it comes to inversion of multi-phase systems with ML and generative models, it is worth investigating whether ML models are first able to invert diffraction measurements for single-phase structures.
Early approaches addressed only part of this problem by realizing that the simulation-to-experiment gap is often a bottleneck, even when starting from assumptions such as symmetry.
For instance, a dense neural network trained on patterns computed from the ICSD\cite{belsky2002new} predicted the likely space group with up to 80\% accuracy on computed patterns, but only 54\% on experimental datasets.\cite{vecsei2019,lafuente2015power}
Data augmentation with convolutional neural networks (CNNs) improved performance on small datasets.\cite{oviedo2019fast}
Nevertheless, symmetry classification leaves the lattice parameters, number of atoms, and atomic species undetermined.
Generative models try to bypass this issue by targeting the full structure rather than the symmetry alone.
For instance, PXRDnet combines a variational autoencoder with a diffusion model to solve structures from nanocrystalline patterns.\cite{guo2025ab}
Other works divided this into two parts: a CNN encodes the pattern to predict an initial unit cell and composition, followed by a diffusion module that refines atomic positions.\cite{riesel2024crystal}
Because compositions are often inferred from the synthesis precursors, conditioning on them narrows the generated structures to the expected chemistry.
Then, spectral representations (especially when benchmarked to be robust to experimental artifacts) help transfer to measured data.\cite{segal2026xrdiff}
Autoregressive transformers, which have succeeded for molecules\cite{bagal2021molgpt} and crystals,\cite{antunes2024crystal} have also been conditioned on diffraction data.
For instance, DiffractGPT retrieves candidates directly when a pattern matches a database entry, and otherwise tokenizes the pattern, generates candidates, and relaxes them with a universal force field.\cite{choudhary2025diffractgpt}
Generated structures are not guaranteed to reproduce the ground truth, but can be used as an input to a downstream Rietveld refinement.\cite{guo2025ab}
For nanoparticles and other systems without periodicity, PDFs can be better suited than PXRD because they reveal local structures.
DeepStruc, for example, inverts PDFs into nanoparticle structures with a graph-based conditional variational autoencoder, mapping the PDF to a low-dimensional latent distribution that is sampled and decoded into atomic coordinates.\cite{kjaer2023deepstruc}
Trained on simulated PDFs, it transfers to experimental nanoparticle PDFs within a relatively constrained structural domain.

Mixtures of crystalline phases add the number, identity, and fraction of phases to the unknowns, while the measurement remains a single pattern.
Initial identification of phases has been performed before using CNNs trained on simulated mixtures of database patterns to recognize the phases in a sample,\cite{lee2020deep} and probabilistic models assign a confidence to each phase.\cite{szymanski2021probabilistic,maffettone2021crystallography}
Such models now analyze diffraction data in autonomous laboratories,\cite{szymanski2023autonomous} though their accuracy is far from perfect in real-life settings.\cite{leeman2024challenges}
Generative models have demonstrated the capability of determining crystal structure directly from single-phase PXRD patterns.\cite{lai2025end,li2025pxrdgen}
Building on this progress, mixed patterns have been decomposed into single-phase patterns\cite{ito2026enabling} and structures of two-phase mixtures can be recovered by decomposing a pattern and generating each phase separately (Fig.~\ref{fig:fig2-cr}b).\cite{woo2026pxrdbench}
Emerging approaches could tackle the remaining accuracy limits by jointly sampling the number of phases, their structures, and their fractions.
Real diffraction data make this harder than single-phase inversion, since overlapping peaks assign the same intensity to more than one phase, minority phases near the detection limit leave a few weak peaks that are easily lost in noise, and amorphous fractions contribute a broad background that Bragg analysis cannot assign to a structure.
Conditioning on both PXRD and PDF, thus constraining both the average and local structure, may be a route for samples with unknown structures.
In addition, most generative models for crystals assume that each site holds exactly one element,\cite{xie2022crystal,zeni2025generative} while Rietveld refinement describes site mixing as a fractional occupancy.
This is highly relevant in practice, as many predicted ordered compounds are usually disordered forms of known phases.\cite{leeman2024challenges,cheetham2024artificial}
Thus, addressing compositional disorder, in which several elements share a crystallographic site, is still a work in progress within this field, and conditional structure inversion is still an emerging direction.\cite{petersen2025dis, wu2026dmflow, yong2024dismai, blessing2026janus, zeni2025generative}

In compositionally disordered crystals, the occupancy for each atom type at each lattice site is probabilistic from bulk average.
Generative models can sample supercells that reproduce both the average occupancies and the chemical short-range order (Fig.~\ref{fig:fig2-cr}c), returning an ensemble of configurations rather than a single averaged cell, but these are still workarounds.\cite{zeni2025generative, blessing2026janus}
In recent work, direct unconditional generation of compositionally disordered cells with averaged occupancy has been proposed.\cite{petersen2025dis, wu2026dmflow}
Models are trained on experimental datasets such as ICSD\cite{belsky2002new} and COD\cite{gravzulis2009crystallography} and directly predict the species occupancy at Wyckoff sites or individual atomic sites, preserving the lattice symmetry while averaging out the short-range order.
Despite the success in generating reasonable candidates, most structures sampled by unconditional generation lie above the convex hull and are therefore thermodynamically unstable, which requires further optimization.\cite{naghdi2025efficient, petersen2025dis}

\subsection{Amorphous and disordered materials}
\label{sec:gen-disorder}

When establishing priors for determining amorphous matter, trial-and-error fitting methods such as RMC, which require long runs and rely on hand-crafted priors, are limited in proposing physically plausible structures.
Generative models instead learn a prior over plausible atomic arrangements (i.e., considering the presence of short-range order) given a dataset of existing structures and then sample from it conditioned on the measurement.
In this case, inversion becomes sampling a data-constrained posterior rather than optimizing a single fit, which can be more efficient from an optimization perspective.
Several models have demonstrated this approach in the last few years.
An early deep generative approach captured some features of amorphous silicon but produced overly disordered structures,\cite{comin2019deep} as also noticed when benchmarking multiple generative models for crystals.\cite{yong2024dismai}
One of the first examples where generation of amorphous matter was demonstrably consistent with the underlying distribution was performed using diffusion models trained on silica and metallic glasses.\cite{yang2025generative}
Sampled configurations reproduced short- and medium-range order, macroscopic properties across compositions, distribution parameters, and were demonstrated to be conditioned on processing conditions such as the cooling rate.
Later models target inverse design of amorphous structures by conditioning on desired properties,\cite{finkler2026inverse,lin2026amshortcut} or learn Boltzmann-distributed samplers directly from an energy function that can be steered toward a target observable.\cite{cheng2026atlas}
Each of these models learns a separate prior, which is later used for downstream tasks without the high-dimensional optimization that makes Monte Carlo-based techniques challenging to converge.

Conditioning on a measurement is simplest when the forward model is differentiable with respect to atomic positions (Fig.~\ref{fig:fig3-cr}b).
In this case, the gradient of the misfit between predicted and measured signals can then steer every denoising step rather than only a final refinement.\cite{chung2023diffusion,fung2022atomic}
Because the measurement enters only at sampling time, the same trained prior can be used to invert different observables, one at a time or jointly, without retraining.
Differentiable forward models are either analytical or learned surrogates, illustrated in Fig.~\ref{fig:fig3-cr}c.
Observables with a closed form in the atomic positions, such as diffraction patterns from the Debye equation, PDFs, and bond-angle distributions, are directly differentiable, and thus require no training and apply to any structure.\cite{guo2026generative,johansen2024gpu}
Observables such as XANES and EXAFS depend on first-principles calculations,\cite{rehr2000theoretical} so neural network surrogates supply both the prediction and its gradient, as in the early uses of a XANES surrogate to guide a diffusion model for amorphous carbon.\cite{kwon2024spectroscopy,carbone2020machine}
Surrogates, however, may only be accurate for structures similar to their training data.
The likelihood can also be learned implicitly rather than computed by a forward model, by training a conditional model directly on pairs of structures and simulated spectra.\cite{okubo2026}
However, accuracy drops for compositions far from the training data are not uncommon, especially because short-range order is strongly related to the elements that make up the amorphous configurations.

\begin{figure}[htb!]
    \centering
    \includegraphics[width=0.8\textwidth]{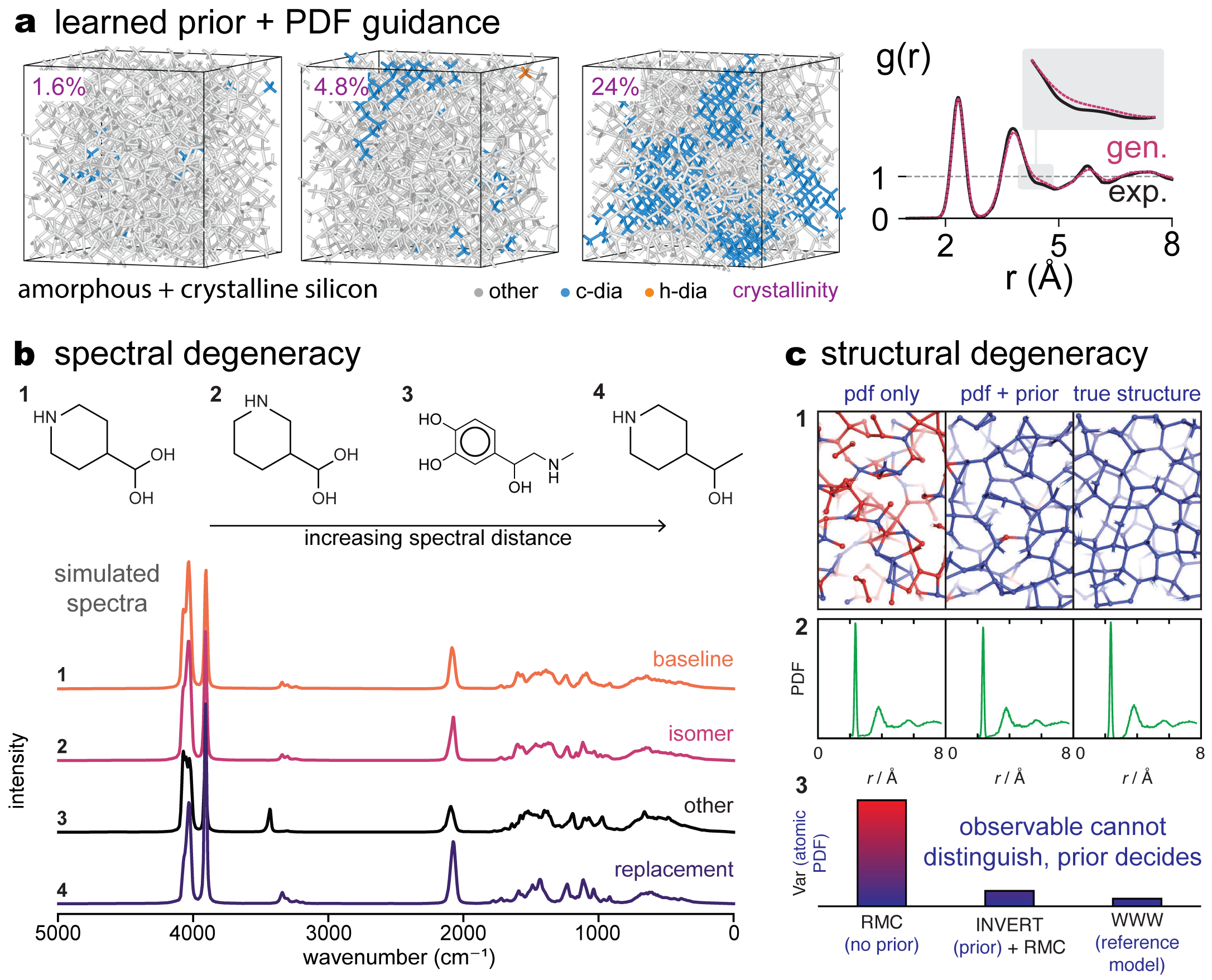}
    \caption{
    \textbf{Examples of limits of structure determination.}
    \textbf{a.} Example of a mixture of crystalline and amorphous phases in silicon (generated by GLASS). Paracrystallinity reproduces the experimental target (black), where the signal is hidden in subtle medium-range features (inset).
    Adapted from Guo and Schwalbe-Koda.\cite{guo2026generative}
    \textbf{b.} Spectral degeneracy in liquid-phase IR spectra. One component of a two component liquid mixture, 4-(dihydroxymethyl)piperidine (1), is shown with its three nearest spectral neighbors, an isomer (2), a structurally related molecule (3) and a molecule with a one-atom substitution (4). Adapted from Melle \textit{et al.}\cite{melle_automatic_2026}
    Copyright: Royal Society of Chemistry.
    \textbf{c.} Structural degeneracy in amorphous materials. Reverse Monte Carlo (RMC) fits the PDF calculated from a known reference model (WWW). (1) Fitting the PDF alone gives a disordered and nonphysical high-entropy structure (left). Adding a hand-crafted prior that every atom has the same local environment (INVERT) recovers a structure (center) close to the reference (right). (2) All three structure PDFs are essentially identical, so the data alone cannot distinguish between them. (3) The variance of the atomic PDFs of each structure separates the nonphysical structure from the physical one. Adapted from Cliffe \textit{et al.}\cite{cliffe2010structure} with permission.
    Copyright: American Physical Society.
    }
    \label{fig:fig4-cr}
\end{figure}

Recently, we proposed the GLASS framework to combine both kinds of forward models in a single guided sampler, in which a score-based diffusion model trained on a small set of simulated structures is steered by the gradient of the misfit with respect to the PDF, bond-angle distribution, x-ray and neutron diffraction, XANES, or EXAFS (Fig.~\ref{fig:fig3-cr}).\cite{guo2026generative}
Because GLASS conditions the same prior on each modality, it makes it possible to compare how much of the structure each observable determines.
For amorphous silicon, for instance, guidance by x-ray diffraction or EXAFS reproduced the target spectrum almost exactly but failed to reproduce the other modalities, whereas guidance by the PDF also recovered the spectra that were not used during generation.
Interestingly, the PDF was the most informative single observable because it directly constrained the interatomic distances at both short- and medium-range despite its known incompleteness.\cite{maffettone2025can}
Related modality pairs, such as XANES and EXAFS or x-ray and neutron diffraction, were largely redundant, and agreement with one observable did not guarantee agreement with others.
Instead, cross-modal consistency emerged from combining guidance with the learned prior, since RMC models fitted only to the PDF fail to reproduce other observables.
Among many examples, GLASS recovered trends in paracrystallinity in experimental amorphous silicon (Fig.~\ref{fig:fig4-cr}a),\cite{laaziri1999high,treacy2012local,rosset2025signatures} a discontinuous drop in intact S$_8$ rings across the liquid--liquid transition in sulfur,\cite{henry2020liquid} and ring statistics of medium-density amorphous ice consistent with reference models,\cite{rosu2023medium} all with priors that were never trained to the target structures.
These early successes hold promise for future elucidation of other amorphous materials across compositions, processing conditions, and spectroscopic modalities.

\section{Perspectives}
\label{sec:perspectives}

\subsection{Cross-cutting comparison: molecules versus materials}
\label{sec:gen-compare}

Generative inversion has developed along parallel lines for molecules and materials.
Despite representation challenges, there are common lessons to be drawn from these developments.
First, both worlds rely on priors that work well when pretrained on structures alone, such as SMILES transformers or unconditional crystal and amorphous models, which compensate for scarce structure-measurement pairs.
Currently, simulation-to-experiment adaptation is more developed for molecules through fine-tuning, pseudo-experimental spectra, and peak-position augmentation.\cite{alberts2024_ir_transformer,alberts2025_ir_benchmarks}
This gap remains pronounced in the inversion of PXRD and PDFs for inorganic systems.
Conversely, guided sampling with differentiable forward models has been continuously developed for amorphous materials but is less frequent for molecular spectra, where conditioning on an encoding of the spectrum still prevails.
Combining generative modeling with traditional methods also offers promising directions.
For instance, Rietveld refinement is quite robust and well-established, and combining samples from a generative model with Rietveld refinement provides a good compromise between elucidation and fast proposal of new structures.

As mentioned in Section \ref{sec:scales}, crystals can be well-defined with datasets, whereas amorphous materials and mixtures are typically challenging to enumerate.
This explains why the choice and coverage of the prior matter even more in the presence of disorder.
Learned inversion remains emerging or open for both molecules and materials (Fig.~\ref{fig:fig2-cr}a), and models for mixtures currently depend on linear-mixing assumptions to generate training data.
In a way, this assumption may hold better in mixtures of solids than in liquid-phase molecular mixtures, whose characterization data may be strongly influenced by interactions between the species.
Across the systems, evaluation also differs: molecules use exact-match accuracy, crystals often use structure matching, and amorphous materials need distributional and physical metrics.

\subsection{Theoretical issues: degeneracy, identifiability, and sampling}
\label{sec:theory}

For disordered materials, the number of independent observations always falls far short of the structural degrees of freedom, but data scarcity is only part of the problem.
Some structures cannot be distinguished by a given observable even in principle, as is well known for distinct configurations sharing pair statistics.\cite{stillinger2019structural,maffettone2025can}
Others are identifiable only with complete, noise-free data.
For instance, Henderson's theorem states that the equilibrium pair distribution function determines the pair potential of a classical system,\cite{henderson1974uniqueness} but it requires the exact function at all distances, so completely different potentials still yield pair statistics that are indistinguishable at measurement precision.\cite{wang2020sensitivity,wang2022realizability}
The meaningful target is therefore the posterior over configurations rather than a single structure, and success should be judged on ensemble properties.

Within this degenerate set, the prior plays a role in ranking proposed configurations.
An inversion method whose only structural criterion is the observable favors high configurational entropy, as in RMC\cite{mcgreevy1988reverse,mcgreevy2001reverse} and in generative models conditioned on the observable alone.\cite{comin2019deep,yong2024dismai}
Detecting this excess entropy requires per-structure measures beyond pair statistics, such as the information entropy of local environments\cite{schwalbekoda2025information} or other system-specific metrics.
Which additional information should select the physical member of the degenerate set, whether energetics, processing history, or further modalities, remains an open question.

Sampling methods also exhibit theoretical limitations.
For instance, diffusion posterior sampling approximates the likelihood using an estimate of the clean sample rather than the instantaneous frame at each step,\cite{chung2023diffusion} the balance between prior and guidance has no general recipe,\cite{guo2026generative} and limited sample diversity or finite simulation cells may underestimate the complexity of structures at large scales.
Furthermore, forward models that do not capture instrument effects such as resolution and background, or that rely on inaccurate surrogate predictors, can bias the posterior in unknown ways.

\subsection{Limitations of generative models for characterization}
\label{sec:gen-limits}

The reliability of generative inversion depends on the right correspondence between the training and experimental domains.\cite{alberts2024_ir_transformer,alberts2025_ir_benchmarks,ficarra_language_2025,lu_deep_2024,han2026nmrvit,diffNMR,riesel2024crystal,segal2026xrdiff,johansen2026realworld,guo2025ab,li2026realpxrd,yu2026equivariant,kjaer2023deepstruc,guo2026generative}
As most models are trained on simulated measurements for which data are abundant, accuracy typically drops on experimental data.
Diffusion models are also susceptible to this distribution shift.\cite{riesel2024crystal,segal2026xrdiff,johansen2026realworld}
Domain-robust spectral representations\cite{segal2026xrdiff} and retrieval-based initialization\cite{diffNMR} are examples of strategies developed to improve model transferability.
The structural prior can also bias reconstruction when the true structure lies in a poorly represented region,\cite{kjaer2023deepstruc} such as a new composition, defect, or degree of disorder, especially when the data discriminate weakly between candidates, as in GLASS.\cite{guo2026generative}

Importantly, agreement with a measurement does not imply physical correctness.\cite{maffettone2025can}
Learned models approximate the statistics of their training data rather than enforcing every constraint, so generated structures can show incorrect coordination, atomic overlaps, or other artifacts even when they reproduce the target observable.
Therefore, each model has to be thoroughly benchmarked to prevent artifacts\cite{yong2024dismai,liu2026pins} from dominating the response and, potentially, the properties of the structures.
Top-$k$ and structure-matching metrics\cite{martirossyan2025glitter,yong2024dismai} establish accuracy in many systems, but do not provide information on whether samples cover the range and relative probability of compatible structures,\cite{schwalbekoda2025information} so questions on robust conditioning and meaningful uncertainty estimates remain largely open in disordered regimes.

\subsection{Limitations of the characterization data}
\label{sec:data-limits}

Simulated and measured signals differ both in the measurement, through instrumental resolution, background, preferred orientation, and self-absorption, and in the simulation, through neglected temperature and anharmonicity, condensed-phase effects, and approximate electronic-structure methods.\cite{scott1996harmonic}
Measurement noise can be modeled (e.g., nuisance parameters in Rietveld refinement), but hard-to-model errors may be mitigated only by data augmentation,\cite{lafuente2015power,oviedo2019fast,szymanski2021probabilistic} fine-tuning on experimental spectra,\cite{alberts2024_ir_transformer,alberts2025_ir_benchmarks} or learning mappings from simulated to pseudo-experimental spectra.\cite{alberts2025_ir_benchmarks}
Experimental data remain scarce relative to simulated data, which can be computed for every cataloged crystal\cite{belsky2002new} or for hundreds of thousands of XANES spectra,\cite{mathew2018high} while experimental counterparts are much smaller.\cite{lafuente2015power}
For liquid mixtures and disordered materials, open datasets that pair measurements with composition, processing history, and instrument metadata are rare.
Mixture training data are  built from weighted sums of pure-component spectra, since no open database of mixture IR spectra exists.\cite{ficarra_language_2025,nist_webbook}
This holds largely for gas-phase molecules, but in liquids intermolecular interactions shift, broaden, and overlap peaks,\cite{smith2009,smiechowski2021,vanmanen2021,mayerhofer2020} which indirect hard modeling accounts for by letting pure-component peaks shift during the fit.\cite{bruno2025,kriesten2008}
Simulated condensed-phase mixture spectra from molecular dynamics with machine-learned potentials are a possible route to realistic training data.
Similarly, amorphous materials often lack a ground-truth structure, so depositing raw data with calibration and sample metadata following the FAIR principles is essential.\cite{konnecke2015nexus,wilkinson2016fair}

Some limits are set by the measurement itself and cannot be overcome by any model, including resolution, data processing ripples, noise, electronic structure of the systems, and invariances.
Since observables are not equally informative and related modalities can be redundant,\cite{guo2026generative} choosing which measurement to make next may matter more than improving the model.
Experimental design formalizes this decision as maximizing the expected information gain,\cite{chaloner1995bayesian} a goal often exploited in closed-loop experiments.\cite{kusne2020onthefly}
A natural next step is extending this strategy from selecting the next sample or condition to selecting the next characterization modality for structure inversion.
However, this is generally challenging without system-specific choices provided by experts.

\subsection{Benchmarking and evaluation guidance}
\label{sec:benchmark}

From an ML perspective, degeneracies and measurement effects discussed above call for benchmarks that go beyond simple reconstruction accuracy (Table~\ref{tab:benchmark}).
Test sets should include held-out experimental data, not only simulated ones, with explicit reporting of the simulation-to-experiment drop, and chemistry-aware splits across unseen compositions, scaffolds, and structure types to measure out-of-distribution behavior.
Observable agreement should be reported alongside distributional and physical metrics for disordered systems to avoid false positives due to degeneracy, and calibration should assess whether the spread of samples reflects true uncertainty.
Finally, traditional baselines such as Rietveld refinement, RMC, and library matching should be evaluated on the same data, together with cost, wall-clock time, and data requirements that allow fair comparison between methodologies.

\begin{table}[htbp]
\centering
\footnotesize
\caption{Quantities of interest (QoI) to evaluate methods for inversion of characterization data.}
\label{tab:benchmark}
\begin{tabular}{p{0.16\linewidth}p{0.42\linewidth}p{0.32\linewidth}}
\toprule
QoI & Example metrics & Evaluates \\
\midrule
Reconstruction & Top-$k$ exact match; structure-matching rate and RMSD & Recovery of a known structure \\
Data agreement & Residuals, PDF $R$-factor, spectral similarity & Consistency with the measurement \\
Physical validity & Energies, coordination, bond-angle and ring statistics, atomic overlaps & Physical plausibility \\
Distribution & Coverage, diversity, distances between distributions of descriptors & Representation of the full posterior \\
Generalization & Simulated-to-experimental accuracy drop; out-of-distribution splits & Robustness \\
Cost & Training data, sampling time & Deployment budget \\
\bottomrule
\end{tabular}
\end{table}

\subsection{Implications beyond atomistic modeling}
\label{sec:beyond}

The same framing applies wherever a measurement is a lossy function of an unknown object: a prior over plausible objects is combined with a forward model, and inversion becomes sampling rather than fitting.
At larger length scales, microstructure reconstruction from tomography or electron backscatter diffraction (EBSD) and mesoscale modeling from small-angle scattering (SAS) are underdetermined in the same way.
Full three-dimensional characterization by tomography or serial sectioning is costly, so a learned prior over microstructures could instead infer a 3D structure from one or a few 2D cross-sections.\cite{seibert2023}
EBSD recovers grain structure, orientation, and phase from Kikuchi patterns, but reconstruction becomes harder as the complexity of the microstructure increases.\cite{abbasi2014}
SAS cannot determine shape and size distributions simultaneously, so traditional fits depend on prior choice of the model, which a learned prior could make explicit.\cite{hollamby2025}

The inversion methods reviewed here, including diffusion posterior sampling and learned priors, are also shared across fields, including medical, astronomical, and remote sensing imaging.
In electroencephalography, for example, scalp potentials must be inverted to localize neural current sources, a problem with non-unique and unstable solutions.\cite{grech2008}
Cultural heritage science is a closer analogue to the mixture problems of this review, since the materials in an artifact are identified from characterization data with limited historical knowledge and little access to ground truth, as sampling is invasive or destructive.\cite{piersgilli2025}
In hyperspectral imaging of paintings, for instance, reflectance spectra of layered mixtures are typically unmixed with algorithms borrowed from remote sensing that minimize reconstruction error under an explicit mixing model, but these models rarely transfer between datasets and are hard to select for poorly characterized samples.\cite{chen2026}
A generative approach could instead sample the materials present and their proportions under a prior informed by historical palettes and trade, returning several hypotheses rather than a single fit.
Nevertheless, validation is indirect, relying on agreement across independent techniques such as X-ray fluorescence or Fourier transform IR spectroscopy, plausibility against domain knowledge, and sparse destructive samples, because labeled datasets are small and the true composition is never known.\cite{demeyer2019}

\section{Outlook}
\label{sec:outlook}

Materials science rests on processing-structure-property relationships, yet many of the properties that matter in practice are governed not by an idealized crystal but by defects, disorder, and the configurations produced by processing conditions.
Amorphous phases, compositional disorder, phase mixtures, and the products of nucleation and liquid-phase transformations in inorganic systems fall in this regime, as do the interacting molecules in liquids that underlie separations, extraction, and other liquid-phase processes.
For these systems, inverting characterization data remains the limiting step: measurements are lossy averages over ensembles, forward models are costly or approximate, and the structural degrees of freedom far exceed the constraints from the data.
As such, interpretation has long relied on expert analysis that is difficult to automate.
Casting inversion as posterior sampling separates what the measurement determines through the likelihood from what the prior should select, and explains why the prior carries a growing share of the inversion as disorder increases.

The same framing connects structure determination directly to advances in generative modeling.
Learned priors, guided sampling with differentiable, or surrogate forward models already recover physically plausible ensembles for molecules, crystals, and amorphous materials, and, with joint conditioning on complementary modalities, could extend to processing-dependent structures and condensed-phase mixtures once realistic training data and benchmarks become available.
Progress will depend as much on choosing which measurements to make and on validating the sampled ensembles as on the models themselves, with the goal of turning characterization data into calibrated distributions of structures that can be linked to processing and properties in realistic materials.

\section*{Acknowledgment}

This work was supported by the U.S. Department of Energy (DOE), Office of Science, Office of Basic Energy Sciences under Award Number DE-SC0025642, the Toyota Research Institute under the Synthesis Advanced Research Challenge, and the Scialog grants \#SA-AUT-2024-024a and \#SA-AUT-2025-032a from Research Corporation for Science Advancement and Frederick Gardner Cottrell Foundation.
Y.J.U.M. acknowledges supplementary funding from the Amazon AI Ph.D. Fellowship at UCLA Samueli.
J.L. acknowledges supplementary funding from the National Science Foundation Graduate Research Fellowship Program.

\section*{Conflicts of Interest}

The authors have no conflicts to disclose.

\section*{Author Contributions}

All authors have contributed to the initial draft and final version of the manuscript.
Y.J.U.M. led the writing and design of figures with assistance from all authors.
D.S.-K. supervised the work and was responsible for funding acquisition.


\end{document}